\documentclass[conference]{IEEEtran}
\usepackage{graphicx}
\usepackage[utf8]{inputenc}
\usepackage[T1]{fontenc}
\usepackage[utf8]{inputenc}
\usepackage[T1]{fontenc}
\usepackage{graphicx}
\usepackage{amsmath}
\usepackage{amssymb}
\usepackage{booktabs}
\usepackage{cite}
\usepackage{url}

\ifCLASSINFOpdf
\else
\fi
\begin{document}
\title{Unsupervised Deep LSTM-Autoencoder for Anomaly Detection in GOOSE-Based Digital Substation}

\author{\IEEEauthorblockN{Hong Nhung Nguyen}
\IEEEauthorblockA{Department of Electronics Engineering\\ Hanyang University\\
Email: nguyennhung@hanyang.ac.kr}
\and
\IEEEauthorblockN{Lilia Tightiz}
\IEEEauthorblockA{Department of Computer Engineering\\
Sejong University\\
Email: liliatightiz@sejong.ac.kr\\}
\and 
\IEEEauthorblockN{Sunwoo Kim}
\IEEEauthorblockA{Department of Electronics Engineering\\
Hanyang University\\
Email: remeo@hanyang.ac.kr\\ }}

%Telephone: (800) 555--1212, Fax: (888) 555--1212}


\maketitle

\begin{abstract}
Modern digital substations increasingly integrate information and communication technologies (ICT) and cyber-physical systems (CPS) to enhance monitoring and control capabilities. However, this integration also exposes substations to a growing risk of cyber attacks, making cybersecurity a critical concern. Intrusion Detection Systems (IDS) offer a promising solution for identifying abnormal behaviors and detecting potential threats. Due to the limited availability of labeled attack data, this paper proposes an unsupervised learning approach using a long short-term memory autoencoder (LSTM-Autoencoder) to detect anomalies in Generic Object-Oriented Substation Event (GOOSE) messages transmitted over process and station bus networks. The method relies on analyzing reconstruction errors to identify deviations from normal communication patterns. Both normal and attack network traffic data are captured to train and evaluate the model. Experimental results demonstrate that the proposed approach achieves an intrusion detection of high accuracy, highlighting its effectivenesgs in enhancing substation
cybersecurity.
\end{abstract}


% \fi
\IEEEpeerreviewmaketitle

\section{Introduction}
The integration of advanced information and communication technologies (ICTs), along with significant advancements in electronic systems within the power sector, has transformed conventional power systems into intelligent and highly interconnected smart grids. This transition, driven by cyber-physical system (CPS) convergence and extensive Ethernet-based communication, 
has significantly increased the surface for cyberattacks.
The pervasive interconnectivity across different cyber-physical layers of the substation automation system (SAS) enables remote execution of monitoring, protection, and control operations. However, this has also introduced numerous cybersecurity vulnerabilities,  integrity, confidentiality, and system availability. Exploitation of these weaknesses can lead to disruptions in communication equipment or physical devices, potentially triggering cascading failures or even large-scale blackouts.

A prominent example is the 2015 cyberattack on the Ukrainian power grid, where attackers deployed the "BlackEnergy" malware to compromise supervisory control and data acquisition (SCADA) systems. This incident enabled unauthorized remote switching of substations, resulting in widespread outages \cite{9369743}. As the frequency and sophistication of cyber threats against critical infrastructure continue to escalate, cybersecurity has become a central requirement for ensuring reliability and resilience in industrial control systems (ICSs). Consequently, a thorough analysis of cybersecurity vulnerabilities in substations is imperative.

The Generic Object-Oriented Substation Event (GOOSE) protocol, defined in the IEC 61850 standard, plays a critical role in substation communications by enabling fast, event-driven message exchange over Ethernet between intelligent electronic devices (IEDs). GOOSE replaces conventional hardwired signaling with high-speed, deterministic, and direct peer-to-peer communication. It is designed to transmit time-sensitive and high-priority messages such as protection trip commands. However, the original IEC 61850 specification, including GOOSE, lacks built-in security mechanisms, raising significant concerns over its susceptibility to malicious access and unauthorized manipulation within substation networks.

To mitigate these risks, the IEC 62351 security standard was developed to specify cryptographic protections for IEC 61850 communication protocols. The initial version introduced digital signature-based authentication using the Rivest-Shamir-Adleman (RSA) algorithm. More recent revisions propose efficient cryptographic techniques such as hash-based message authentication codes (HMAC) and Galois message authentication codes (GMAC) \cite{8918111}. While these techniques enhance data integrity and authenticity, their practical deployment faces challenges. The adoption of IEC 62351 requires frequent firmware and hardware updates across IEDs, which may affect real-time performance and exceed the computational capabilities of legacy substation equipment.

Furthermore, cybersecurity is not a static implementation. Maintaining secure communication requires continuous updates of cryptographic keys, digital certificates, and firmware patches. Legacy devices such as meters, switches, and relay controls, many of which lack modern security features, need to be retrofitted or replaced. Additional complexities arise from integrating security updates into IED firmware architectures while minimizing system downtime. In some cases, vendors offer remote firmware patching solutions from engineering centers. Nevertheless, many IEC 61850-compliant vendors are reluctant to adopt full IEC 62351 measures due to the tight latency constraints of GOOSE communication and limited processing power of IEDs \cite{65721041554}.

To further enhance substation security, research has investigated complementary approaches beyond cryptographic protections. For example, ED4GAP \cite{Bohara2020} presents a network-level system that performs out-of-band traffic analysis to detect GOOSE poisoning attacks in real time. Despite such advances, many implementations of GOOSE remain vulnerable, highlighting the necessity for additional protective layers such as Intrusion Detection Systems (IDS).

IDS frameworks function by monitoring system activities and network telemetry such as packet statistics, header metadata, and payload content alongside host-based information like process behavior, system calls, and log files. Two principal IDS paradigms exist: signature-based detection, which matches known attack patterns, and anomaly-based detection, which flags deviations from established behavioral baselines \cite{8684225}.

Recent efforts have focused on employing artificial intelligence (AI) and machine learning (ML) techniques to develop adaptive IDS models capable of detecting zero-day threats. Widely used ML algorithms in this domain include Naive Bayes, Decision Trees (DT), and Support Vector Machines (SVM)\cite{Dong2016}. These models are typically trained to output either binary (normal vs. attack) or multi-class labels that identify specific attack types. With the growing role of ICT in substation operations, government and industrial reports consistently rank cyber intrusions among the top threats to power grid stability 
\cite{SUN201845,8681044,5504793}.

The hybrid nature of power substations—encompassing both cyber infrastructure and physical assets renders cybersecurity a fundamental, rather than optional, requirement. Substations rely on timely, secure data exchange over IT networks, and any breach can significantly disrupt operations. Therefore, IDS technologies are increasingly recognized as essential components of a layered defense strategy. 

In addition, the current substation IDS solutions, whether or not they are based on supervised learning, have a number of practical limitations. Zero-day threats cannot be detected by signature-based methods since they rely on predefined attack patterns. When attackers create packets that nonetheless adhere to IEC 61850-1 semantics, specification-based intrusion detection systems (IDSs) frequently fail. Large amounts of high-quality labeled attack data, which are hard to come by in operating substations and frequently fail to generalize across installations, are crucial for supervised machine learning models.
On the other hand, the suggested unsupervised LSTM-Autoencoder does not require labeled assault instances in order to immediately learn the temporal structure of typical GOOSE traffic. Increased reconstruction error is a sign of deviations brought on by spoofing, manipulation, or malicious packets that are semantically compatible. This makes it possible to detect assaults even when they imitate authentic IEC-compliant patterns.

The proposed model leverages a Long Short-Term Memory Autoencoder (LSTM-AE) to detect abnormal communication patterns, functioning as an effective anomaly detection solution that does not require labeled attack data. This approach enhances the overall resilience of digital substations by enabling timely identification and mitigation of cyber intrusions. Given the scarcity of labeled attack data, this study adopts an unsupervised learning approach using a Long Short-Term Memory Autoencoder (LSTM-AE) to detect anomalies in GOOSE communications. By learning normal traffic patterns and identifying deviations through reconstruction errors, the model effectively detects abnormal behaviors without prior knowledge of attack signatures. This enhances intrusion detection capabilities and strengthens the resilience of digital substations against cyber threats.

The main contributions of this paper are as follows:
\begin{itemize}
    \item This is the first study to employ an unsupervised LSTM architecture for anomaly detection within IEC 61850 GOOSE messaging.
    \item The proposed LSTM-Autoencoder model achieves a high detection accuracy. This demonstrates its robustness for time-series data when coupled with proper data preprocessing.
   
\end{itemize}

The rest of this paper is structured as follows. Background information on cutting-edge intrusion detection systems pertaining to the security of GOOSE frame packets is provided in Section 2.   The suggested LSTM autoencoder-based IDS for identifying anomalies in GOOSE communication is presented in Section III, and the experimental validation is shown in Section IV. Finally, Section V concludes the paper.

\section{Cybersecurity Vulnerability of a Digital Substation}

An attack on a substation refers to any malicious action in which an adversary, either internal or external, alters, disrupts, or disables the normal operation of protection, automation, or control devices through various attack vectors. Modern substations face not only physical security risks but also significant cyber vulnerabilities. Because many substations operate as unmanned facilities, they are frequently accessed remotely by corporate offices or maintenance workstations. This remote connectivity increases the risk of intrusion, as attackers may exploit dial-up connections, VPN links, or other wireless interfaces integrated into the substation network.

Remote access points (RAPs) often lack robust security controls; misconfigured firewalls, weak authentication mechanisms, or outdated software can create exploitable weaknesses. Once compromised, these entry points can enable adversaries to trigger unauthorized circuit breaker operations or gain access to sensitive operational data~\cite{9133698}. Consequently, identifying existing vulnerabilities and assessing potential cyber threats within a substation environment is essential for developing effective countermeasures and ensuring resilient and secure power system operations.

\subsection{Cyber-Physical System of a Digital Substation}

% The substation is organized into 3 levels, i.e., the station, bay, and process. The station level may consist of various types of equipment such as a user interface, gateways, a database, a router, a server, a firewall, a global positioning system (GPS), workstations, engineering facilities, and RAPs. These devices enable communication between substations and external systems. Protection and control IEDs and phasor measuring units (PMUs) are bay-level equipment. The sensors, actuators, switchyard equipment, current transformer (CT), voltage transformer (VT), and CBs are installed at the substation field. A digital substation uses IEC 61850-based communication protocols, e.g., GOOSE, SV, and MMS. GOOSE, with a peer-to-peer structure, is used for sending tripping signals from protective IEDs to CBs over the process bus network. The voltage and current samples are transmitted between MUs and IEDs. MMS, with a client and server structure, is used to track, control, and report between the user interface and the IEDs. The proposed ML-based IDS is located at the bay level, so it can access both station and process bus networks.

Existing research has shown that cyberattacks on critical infrastructure are both feasible and capable of causing substantial financial, privacy, and safety impacts. STRIDE threat modeling provides a systematic approach for identifying security vulnerabilities within cyber–physical systems (CPS), assessing the potential effects and risks associated with their exploitation, and guiding the development of appropriate mitigation strategies. As in \cite{en17153745}, STRIDE is used to analyze the complex substation architecture by constructing data-flow diagrams (DFDs) and mapping cyber threats to each system component to ensure more secure and reliable operation.

\subsection{Potential Cyber-Attack Scenarios}
After evaluating the cybersecurity vulnerabilities by STRIDE, this section discusses multiple attack scenarios by which the attackers can attack and disrupt the normal operations of the substation by transmitting falsified GOOSE communication through tampering, spoofing, and DoS attacks.
Threats may emerge from different sources, e.g., authorized (internal agents) or unauthorized (external agents) users. So, this section explains a variety of cybersecurity failure scenarios, including problems due to the compromised equipment functionality, data integrity attacks, communication failures, or human errors. It describes a cybersecurity analysis by identifying the adversary’s objectives of attack using a graphical, structured tree notation of multiple coupling attack leaves from each node.

%%%%%%%%%%%%%%%%%%%%%%%%%%%%%%%%%%%%%%%%%%
\section{Proposed Method}

% In this section, we p

In this section, we propose an LSTM-autoencoder-based IDS that learns normal GOOSE traffic patterns in an unsupervised manner and detects anomalies as deviations from these patterns. The proposed method consists of two phases: (1) feature selection and input data preparation and (2) anomaly detection. In the first phase, key features are extracted from GOOSE packets and preprocessed to serve as inputs to a deep learning model. In the second phase, an LSTM autoencoder is trained on normal operational data and used to detect cyber attacks (as defined by the STRIDE model) by analyzing reconstruction error.
\subsection{Data Processing}

\subsubsection{Feature extraction}

% Feature extraction is needed to apply an AI model for intrusion detection based on network traffic data. 
% First, we extract information for the critical features of the GOOSE packet by using Pyshark.

% Then, from the data collection process, the network packets in raw format are unsuitable for the deep learning model. So, we extracted the features in order to apply the ML model to the GOOSE data. The data are extracted in *.pcap format and saved in a *.csv format, which consists of the header and raw data tracking.

Feature extraction is a crucial step in applying AI-based intrusion detection methods to network traffic, as raw packet captures contain extensive low-level information that is not directly usable by machine learning models. In this study, we begin by employing Pyshark, a Python wrapper for the Wireshark packet analysis tool, to parse and extract the essential fields from each GOOSE message. These fields include critical attributes such as sequence numbers, state numbers, timestamps, dataset identifiers, and other IEC 61850–specific header elements that exhibit strong temporal and behavioral patterns relevant for anomaly detection. \\

During the data collection phase, GOOSE traffic is captured in its native *.pcap format, which preserves the full packet structure but is not suitable for deep learning models due to its complexity, unstructured layout, and inclusion of protocol layers that are irrelevant to anomaly analysis. To address this, we perform a preprocessing pipeline that converts each packet into a structured set of features. The extracted information is then transformed into a *.csv format, where each row represents a packet instance and each column corresponds to a selected feature. This structured dataset includes both header-level information and key raw data elements necessary for temporal modeling.

The conversion process not only standardizes the data but also significantly reduces noise by removing unused protocol fields, malformed packets, and redundant metadata. This ensures that the final dataset is clean, consistent, and optimized for efficient training of deep learning models such as the LSTM-Autoencoder. Furthermore, organizing the data in tabular form allows for reproducibility, facilitates comparative analysis with other machine learning algorithms, and simplifies integration into subsequent stages of the anomaly detection pipeline.

In deep learning, the features of the data pose a great influence on the performance of the trained model. Therefore, choosing the suitable features for the training model is an essential task. 

\subsubsection{Data Processing}

Data preprocessing is essential to convert raw GOOSE data into a suitable format for neural network input \cite{bookpython}. 
% As presented in Table \ref{table:feature}, the dataset consists of six numerical and three categorical features. 

To utilize this data in the model, the categorical features are transformed into numerical values using the label encoding technique. For the numerical features, min-max normalization is applied to scale the values between 0 and 1. The normalized value $m'$ is computed as

\begin{equation}
   m' = \frac {m - \min _{s}}{\max _{s} - \min _{s}},
\end{equation}

where $m$ is the raw value of the $v$feature, and $\min_{s}$ and $\max_{s}$ represent its minimum and maximum values, respectively.

The input feature vector for the LSTM autoencoder at time $t$ is defined as

\begin{equation}
   \textbf{x}_t = \{ x_{t,1}, x_{t,2}, ..., x_{t,f_{n}} \},
\end{equation}

where $f_n$ denotes the total number of features extracted from each GOOSE packet.

GOOSE messages are periodically transmitted across the substation network, especially in response to power system events such as breaker trips, line faults, voltage sags, and transformer disturbances. These events may be caused by cyberattacks or natural system operations.

Accurate identification and interpretation of such events are critical for ensuring the reliability and resilience of power systems. Thus, an event analysis process is employed, wherein recent system behaviors are compared with historical logs of normal operations to detect abnormalities and evaluate potential faults.

\subsection{Intrusion Detection System Based on LSTM-Autoencoder}

Conventional methods face limitations such as the need to learn from scratch, susceptibility to overfitting, and difficulties with retaining long-term information, especially as data volume grows or inter-variable relationships become more intricate. While sequential learning models offer partial solutions to these challenges, accurately capturing the temporal and spatial dynamics remains a complex task. In this experiment, we applied a novel two-stage model that integrates an autoencoder (AE) and long short-term memory (LSTM) network \cite{10101759}, complemented by a data preprocessing phase, to enhance the identification of attack categories from normal network traffic.

The LSTM sequence comprises multiple LSTM units designed to capture temporal dependencies in the data. Both the encoder and decoder are constructed using these LSTM sequences. Once the input is encoded, the resulting bottleneck features are passed to the decoder to reconstruct the original data. The reconstruction error calculated using the squared difference between the input and the output is used to adjust the network parameters. It is worth noting that the proposed model does not incorporate a bidirectional LSTM architecture. The equations below detail the operations within the LSTM network.

\begin{figure}[htp]
  \centering
  \includegraphics[width=\linewidth]{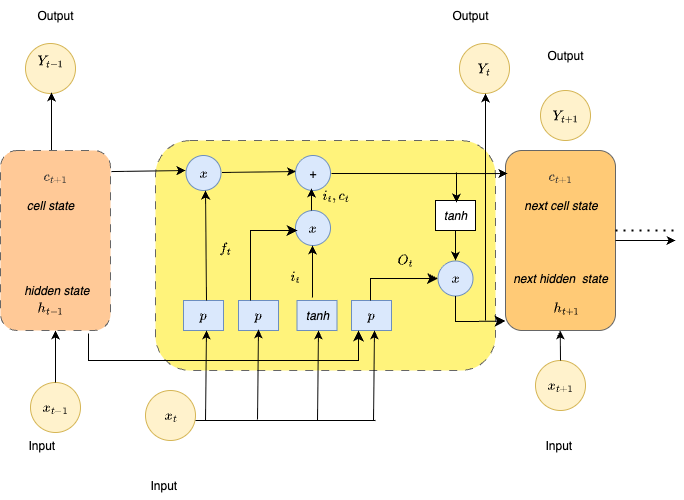}
  \caption{LSTM Architecture}
  \label{fig:lstmarchitecture}
\end{figure}

\paragraph{LSTM cell.}
Given input $x_t$ and previous states $(h_{t-1}, c_{t-1})$, the LSTM updates are

\begin{equation}
    \label{ftlabel}
    f_t = \sigma\!\left(W_f [h_{t-1};x_t] + b_f\right),
\end{equation}
\begin{equation}
    \label{itlabel}
    i_t = \sigma\!\left(W_i [h_{t-1};x_t] + b_i\right),
\end{equation}
\begin{equation}
    \label{Ctlabel}
    \tilde{c}_t = \tanh\!\left(W_c [h_{t-1};x_t] + b_c\right),
\end{equation}
\begin{equation}
    \label{ctlabel}
    c_t = f_t \odot c_{t-1} \;+\; i_t \odot \tilde{c}_t,
\end{equation}
\begin{equation}
    \label{otlabel}
    o_t = \sigma\!\left(W_o [h_{t-1};x_t] + b_o\right),
\end{equation}
\begin{equation}
    \label{htlabel}
    h_t = o_t \odot \tanh(c_t).
\end{equation}

The decoder maps hidden states to reconstructions, e.g.
\begin{equation}
    \hat{x}_t = W_y h_t + b_y ,
\end{equation}
and we train by minimizing the mean squared reconstruction error
\begin{equation}
    \mathcal{L}_{\text{rec}}=\frac{1}{T}\sum_{t=1}^{T}\|x_t-\hat{x}_t\|_2^2 .
\end{equation}

\noindent
Here, $\sigma(\cdot)$ is the logistic sigmoid, $\odot$ is the element-wise product, 
$[h_{t-1};x_t]$ denotes concatenation, $W_\ast$ and $b_\ast$ are learnable weights and biases,
$\tilde{c}_t$ is the candidate cell state, $c_t$ the cell state, and $h_t$ the hidden state.
Equations~\eqref{ctlabel} and \eqref{htlabel} follow the standard LSTM formulation used in our model (unidirectional; no bidirectional layers).

The input gate determines if input data will be retained, the forget gate determines whether data will be lost, the cell records the processing status, and the output gate delivers the result. This architecture was built specifically to overcome the gradient issue in RNNs.

In this study, encoders based on unsupervised training are employed to reinstate the latent vectors to the input sequences, driving the encoders to learn how to create more meaningful latent vectors, hence mitigating the issue of feature loss and local optima in the training process. The two auxiliary decoders, like the prediction decoder, use the mean square error loss function. The global loss function may then be derived by weighted addition of the loss function, as shown in Equation \ref{mse_eqn} for MSE and \ref{mae_eqn} for MAE.

\begin{equation}
    MSE = \frac{1}{n} \sum^n_{i=1} (y_i - \hat{y}_i)^2
    \label{mse_eqn}
\end{equation}

\begin{equation}
    MAE = \frac{\sum^n_{i=1} |y_i - x_i|}{n} 
    \label{mae_eqn}
\end{equation}

%During the training process, in order to achieve the optimized hyperparameters such as batch size, and learning rate, we conducted extensive experiments with different parameters to decide on our model. The best parameter will be selected to get the highest result at the end of the tuning process. 
%Table \ref{parameter} presents the minimum and maximum ranges for each hyperparameter.  
To determine the optimal hyperparameters, we conducted extensive experiments during the training process. Table \ref{parameter} presents the minimum and maximum ranges (search space) for each hyperparameter. The parameters yielding the highest performance were selected for the final model. 

\begin{table}[htp]
\centering
\caption{Minimum and maximum bounds for hyperparameter optimization.}
\label{parameter}
\begin{tabular}{lcc}
\toprule
\textbf{Parameter} & \textbf{Minimum} & \textbf{Maximum} \\ 
\midrule
LSTM Layers     & 2       & 5 \\
Learning Rate   & 0.0001  & 0.005 \\
Batch Size      & 8       & 128 \\
LSTM Hidden Units & 125 & 196  \\
\bottomrule
\end{tabular}
\end{table}

\section{PERFORMANCE ANALYSIS FOR INTRUSION DETECTION SYSTEM}

To illustrate the effectiveness of our suggested method for anomaly detection, evaluations are carried out. Three case studies of GOOSE cyber intrusion and detection for spoofing, tampering, and denial-of-service attacks are combined in the results. To detect the out-of-order stNum and sqNum, the most recent edition of IEC 62351-6 suggests using a GOOSE replay protection state machine. 

However, it is difficult to identify cyberattacks using this new state machine if the injected aberrant GOOSE packet meets with the IEC 61850-8-1 semantics.  Assume that the cybercriminals injected aberrant GOOSE with stNum 6 and sqNum 1, while the current GOOSE stNum is 5 and sqNum is 12. 
Since it adheres to the IEC 61850-8-1 semantics, the new GOOSE replay protection state machine (IEC 62351-6) is unable to identify the abnormality of the injected GOOSE packet. 
As a result, we have simulated three distinct GOOSE attack types using IEC 61850-8-1 semantics, and the suggested ML-based IDS is designed to tackle these new issues.

All of the data in our experiments typically was divided into two sets: a training set and a testing set that contained 90 \% and 10 \% of the data's GOOSE message samples, respectively. Ten percent of selected at-random GOOSE message stream samples are used for validation in the training set. We utilized a TensorFlow and Keras framework for building and executing models. \cite{bookkeras}.

\begin{figure}[htp]
  \includegraphics[width=\linewidth]{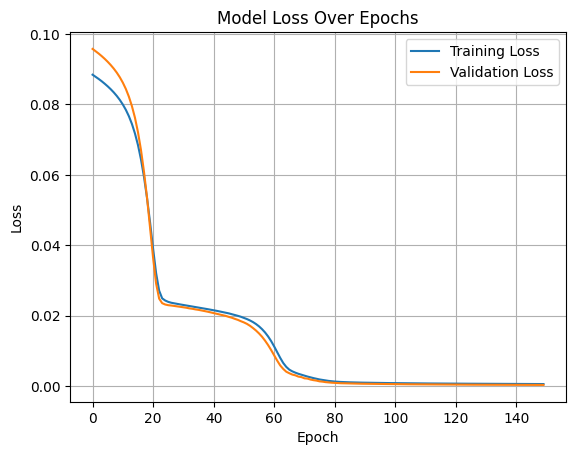}
  \label{fig:training_loss}
\end{figure}

Figure~\ref{fig:training_loss} illustrates the training loss curve of the LSTM-Autoencoder model across 150 epochs. The loss starts at a relatively high value and exhibits a steep decline during the initial epochs, indicating rapid learning of normal GOOSE traffic patterns. As training progresses, the loss gradually decreases and begins to around epoch 35, eventually stabilizing at a low value. This convergence behavior suggests that the model has effectively learned the temporal features of the input data. The smooth and consistently decreasing trend of the loss curve also indicates the absence of overfitting or instability during training. Such performance is desirable in unsupervised anomaly detection, as it implies that the model is well-trained to reconstruct normal communication patterns, and any future deviation (i.e., higher reconstruction error) can be confidently interpreted as anomalous behavior in the GOOSE messages. 

% As shown in Table \ref{tab:accuracy3model}, we compare the performance of the proposed LSTM-AE model with a DNN model with optimal settings. As shown in Table \ref{tab:accuracy3model}, the proposed model outperforms the SVM with a significant margin of 4.5\% in accuracy and provides a better performance compared with the DNN
% model \cite{en17153745}. 
%The proposed model achieves an F1-score of 0.97, which indicates an excellent balance between precision and recall.

% \begin{table}
% \caption{Comparison of classification accuracy of the models.}
% \label{tab:accuracy3model}
% \centering
% \begin{tabular}{p{8.5cm} p{3cm}}
% \hline
% \textbf{Method} & \textbf{Average classification accuracy} \\
% \hline
% Proposed LSTM-Autoencoder & 99\% \\
% Deep Neural Network (DNN)~\cite{en17153745} & 98\% \\
% Support Vector Machine (SVM) & 94.5\% \\
% \hline
% \end{tabular}
% \end{table}

% \begin{table}[H]
%     \caption{Comparison of classification accuracy of the models} \label{tabaccuaracy3model}
%     \centering
%     \begin{tabularx}{\textwidth}{CCCCC}
%     \toprule
%     \textbf{Methods} & \textbf{Average Classification Accuracy}\\
%     \midrule
%     Proposed LSTM-Autoencoder&$99$\%\\
    
%     \midrule 
%     Deep Neural Network (DNN)&$98$ \% \cite{en17153745}\\
%     \midrule
%     Support Vector Machine (SVM)&$94.5$\%\\

%     \bottomrule
%     \end{tabularx}
% \end{table}

\begin{figure}[htp]
  \includegraphics[width=\linewidth]{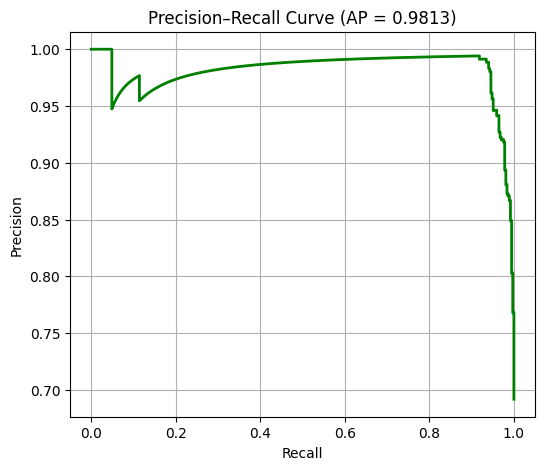}
  \caption{the precision–recall curve of the LSTM Autoencoder}
  \label{AP}
\end{figure}

In addition, Figure \ref{AP} shows strong anomaly-detection performance with an average precision (AP) of 0.9813. The precision–recall curve demonstrates that the LSTM autoencoder maintains high precision across a wide recall range, indicating reliable separation between normal and anomalous GOOSE packets. The model’s high Average Precision (0.9813) confirms its robustness in class-imbalanced conditions, with precision remaining above 0.95 until very high recall levels. With a precision of 0.9943 and a recall of 0.947, the proposed model achieves an F1-score of 0.97, demonstrating an excellent balance between precision and recall. Overall, the curve shows that the model effectively captures the implicit  structure of normal traffic, making it well appropriate for real-time anomaly detection in digital substations.

\section{CONCLUSION}

This study examined the cybersecurity vulnerabilities of IEC 61850-based digital substations and demonstrated that despite the availability of cryptographic measures such as those recommended in IEC 62351-6, practical deployment constraints leave GOOSE communication exposed to sophisticated attacks that comply with protocol semantics. To address these limitations, we developed an unsupervised LSTM-Autoencoder intrusion detection system capable of learning the temporal characteristics of normal GOOSE traffic and identifying deviations based on reconstruction error. While future work will validate this method across a wider spectrum of attack types and operational environments, the proposed framework currently serves to enhance the resilience of critical energy infrastructure. 

% Moreover, the proposed intrusion detection framework aligns with the United Nations Sustainable Development Goals by enhancing the security and resilience of digital substations, which are fundamental to modern energy systems.


\section*{Acknowledgment}
This work was supported by the Institute of Information \& Communications Technology Planning \& Evaluation (IITP) grant funded by the Korean government (MSIT), No. RS-2024-00397216, Development of the Upper-mid Band Extreme Massive MIMO (E-MIMO).

% \bibliography{sample.bib}
\bibliographystyle{IEEEtran}
\bibliography{sample}

\end{document}